\documentclass[11pt]{article}
\usepackage[T1]{fontenc}
\usepackage{graphicx}
\usepackage{natbib}
\usepackage{authblk}
\usepackage{mathtools}
\usepackage[a4paper,margin=1in]{geometry}
\usepackage{amsmath,amstext,amsthm,amssymb,amsfonts,physics,bbm}
\usepackage{enumitem}
\usepackage{comment}
\usepackage{fixme}
\usepackage{framed}
\usepackage{algorithm}
\usepackage[noend]{algpseudocode}
\usepackage{xcolor}
\usepackage{tikz}

\usepackage{framed}
\usepackage{caption}

\definecolor{xdxdff}{rgb}{0.5,0.5,1}
\usepackage{pgfplots}
\pgfplotsset{compat=1.15}
\usepackage{mathrsfs}
\usepackage[margin=1in]{geometry}
\usetikzlibrary{arrows}
\usetikzlibrary{shapes}
\usetikzlibrary{plotmarks}
\usetikzlibrary{arrows}
\usetikzlibrary{trees}
\usepackage{tikz-qtree}
\usepackage{float}
\usepackage{pgfplots}
\usepackage{mathrsfs}
\usepackage{graphicx}
\usepackage{fullpage}
\newtheorem{theorem}{Theorem}
\usepackage{pgfplots} \pgfplotsset{compat=1.15} \usepackage{mathrsfs}
\usepackage{tabularx}
\usetikzlibrary{arrows}
\usepackage{thmtools,thm-restate} 
\usepackage{caption}
\PassOptionsToPackage{pagebackref}{hyperref} 
\RequirePackage{hyperref}
\hypersetup{
    colorlinks=true,
    linkcolor=red, 
    citecolor=blue, 
    filecolor=cyan, 
    urlcolor=ForestGreen, 
}
\renewcommand*{\backref}[1]{}
\renewcommand*{\backrefalt}[4]{
    \ifcase #1 (Not cited.)
    \or        (#2)
    \else      (#2)
    \fi
}
\RequirePackage[capitalize, noabbrev]{cleveref}

\newtheorem{clm}{Claim}

\newtheorem{definition}{Definition}

\newtheorem{fact}{Fact}

\newtheorem{proposition}{Proposition}

\allowdisplaybreaks

\DeclarePairedDelimiter{\ceil}{\lceil}{\rceil}

\DeclareMathOperator*{\argmax}{arg\,max}

\DeclareMathOperator{\Var}{Var}
\def\E{\mathop{{}\mathbb{E}}}

\def\1{\mathds{1}}

\newcommand{\ind}[1]{\mathbf{1}  \left[#1\right]}
\def\sw{\mathsf{SW}}
\def\opt{\mathsf{OPT}}

\def\O{\mathcal{O}}

\def\mcV{\mathcal{V}}
\def\mcC{\mathcal{C}}
\def\mcI{\mathcal{I}}
\def\mcM{\mathcal{M}}

\newcommand{\KL}[2]{D_{\mathrm{KL}}\!\left(#1 \,\middle\|\, #2\right)}
\newcommand{\kldiv}{\mathrm{kl}}
\newcommand{\jhat}{\hat{\jmath}}
\DeclareMathOperator{\Bin}{Bin}
\DeclareMathOperator{\Ber}{Ber}
\newcommand{\PT}[1]{P_{#1}^{T}}
\newcommand{\SW}{\mathrm{SW}}

\providecolor{ForestGreen}{cmyk}{0.91,0,0.88,0.12}

\author{%
  Umang Bhaskar\thanks{Tata Institute of Fundamental Research, Mumbai.
    \href{mailto:umang@tifr.res.in}{\texttt{umang@tifr.res.in}}}%
  \qquad
  Gunjan Kumar\thanks{IIT Kanpur.
    \href{mailto:gunjan@cse.iitk.ac.in}{\texttt{gunjan@cse.iitk.ac.in}}}%
  \qquad
  Soumyajit Pyne\thanks{Tata Institute of Fundamental Research, Mumbai.
    \href{mailto:soumyajit.pyne@tifr.res.in}{\texttt{soumyajit.pyne@tifr.res.in}}}%
}

\begin{document}
\title{Near Optimal Bounds on Distortion with Probabilistic Cardinal Information}

\maketitle              

\begin{abstract}

    Voting mechanisms typically take as input the ordinal ranking of the candidates from each voter, and output a winning candidate. An important measure of the quality of a voting mechanism is the distortion: the worst-case ratio of the total utility of the optimal candidate, to the total utility of the candidate returned by the mechanism. For randomized ordinal mechanisms, tight bounds of $\Theta(\sqrt{m})$ on the distortion are known, where $m$ is the number of candidates. We explore the distortion for mechanisms that obtain a small amount of probabilistic cardinal information from the voters, and show that when the number of voters is large compared to $m$, this reduces the distortion significantly. 
    
    We first study rank-oblivious mechanisms, that are not given the ordinal rankings of the voters. Instead, these mechanisms can query the voters for their cardinal utilities for candidates. We show that a simple uniform sampling mechanism, with $\tilde{O}(m^2)$ queries, obtains nearly-optimal distortion. Further, this bound is tight, even for randomized adaptive mechanisms that are rank-oblivious. Thus, a little bit of cardinal information considerably outweighs ordinal information in this setting. Next, we study rank-sensitive mechanisms, that are given the ordinal rankings and can additionally query the cardinal utilities. We show that the ordinal rankings help considerably: a mechanism based on harmonic importance sampling achieves constant distortion in $\tilde{O}(m)$ queries, and again this bound is tight for all randomized adaptive mechanisms. Our query bounds are independent of the number of voters, and hence even in large elections, a small number of cardinal queries suffices to obtain near-optimal distortion.
\end{abstract}

\section{Introduction}
\label{sec:intro}

A voting mechanism is a method for aggregating the preferences of a set of voters over a set of outcomes or candidates. Voting mechanisms are used to decide the members of a committee, the president of a country, how a municipal budget is to be allocated, whether an accused is convicted, and the outputs of movie recommendation systems. In most mechanisms, each vote typically conveys ordinal information --- either each voter's top candidate, top $k$ candidates, or a ranking of the candidates. However, classical social choice assumes that the voters have underlying \emph{cardinal} utilities, so that each voter has a numeric utility for each candidate. These are the von Neumann-Morgenstern utilities, and are required, e.g., to evaluate voter preferences over randomized outcomes. The ordinal rankings expressed by voters then correspond to these utilities, so a voter that has higher utility for candidate $j$ than $j'$ must also rank $j$ higher than $j'$.

Given the existence of these utilities, a natural objective for a voting mechanism is to choose a candidate that maximizes the utilitarian social welfare, or the total utility of the voters. If the mechanism were given the cardinal utilities of the voters, this would be simple. However with just ordinal information, this is more difficult, and a measure of the practical utility of a mechanism is how well it approximates the maximum welfare. The notion of distortion was introduced by Procaccia and Rosenschein~\cite{ProcacciaR06} to capture this, defined as the worst-case ratio of the welfare of the optimal candidate, to the (expected) welfare of the candidate chosen by the mechanism.

Following this, there has been a spate of work on obtaining bounds on the distortion of various mechanisms. Typically, voter utilities are assumed to be unit-sum, so that for each voter, the sum of her utilities over the set of candidates is 1. This places voters on an equal footing (e.g.,~\cite{Aziz20}). The popular plurality voting rule has distortion $\Theta(m^2)$, and this is the best possible for deterministic voting rules~\cite{CaragiannisNPS17,CaragiannisP11}. Randomized voting rules, that return a distribution over candidates, significantly improve upon this, and mechanisms with distortion $\Theta(\sqrt{m})$ are known~\cite{BoutilierCHLPS15,EbadianKP022}. Ideally, one would like to obtain distortion close to 1. However even randomization cannot achieve this: every randomized voting rule has a distortion of $\Omega(\sqrt{m})$~\cite{BoutilierCHLPS15}.

One way to achieve lower distortion is to impose a structure on the election. A particularly successful research direction assumes the voters and candidates are embedded in a metric space. Voters have costs, instead of utilities, and a voter's cost for a candidate is her distance from the candidate. The objective is to select a candidate with minimum social cost. A long line of work showed a tight bound of 3 on the distortion for deterministic mechanisms in this setting~\cite{GkatzelisHS20,KizilkayaK22,MunagalaW19}. Randomization helps here as well, and upper and lower bounds of 2.753 and 2.1126 respectively on the expected distortion are known~\cite{CharikarR22,CharikarRWW24}.

For instances lacking such structure, another means to improve the distortion is to allow the mechanism a limited amount of cardinal information. Thus a mechanism obtains the ordinal ranking of each voter, and can also query each voter about the cardinal utility of some candidates (called cardinal queries). This is the direction pursued by Amanatidis et al.~\cite{AmanatidisBFV21}, who give a deterministic mechanism that for any integer $k$, achieves distortion $O\left(m^{1/(k+1)}\right)$ with $k \, \log m$ queries per agent.\footnote{This upper bound in fact holds even without the unit-sum assumption.} Thus with $O(\log^2 m)$ queries per agent, their mechanism achieves constant distortion. They also show that any deterministic mechanism that makes one query per agent has distortion at least $\Omega(\sqrt{m})$, matching the bound for randomized ordinal mechanisms. Thus for constant distortion, these mechanisms require $O(n \log^2 m)$ total queries. These results are extended by Ebadian and Shah, who obtain distortion $O\left((\min\{m,n\})^{1/\lambda}\right)$ with $\lambda$ queries per agent for any constant $\lambda$. 

All of these results require that each is queried voter multiple times. It is easy to see that without any normalisation assumption, it is necessary to query each voter for any finite distortion. For large electorates, when $n > m$ and with normalised valuations, can we do better? In their influential survey, Anshelevich et al.~(\cite{AnshelevichFSV21}) pose this as an open problem: \emph``What other meaningful ways of eliciting limited cardinal information can be used to improve the distortion in metric or normalized social choice?'' 

Other than the large number of queries, a second drawback of these mechanisms is the dependence of the query mechanism on the ordinal information, which requires the mechanism to interact with the voters multiple times, making these mechanisms highly impractical. One would like a non-adaptive mechanism, that does not require multiple rounds of interaction with the voters. An ideal mechanism would be one that does not depend on the ordinal ranking at all, and with a small number of cardinal queries, gives near-optimal distortion. 

In our work, we focus on the total number of queries, when the number of voters $n$ is large compared to $m$ and voter valuations are normalised.  Ebadian and Shah~\cite{ebadian2025every} note that ”when the number of agents is significantly higher than the number of candidates ... is a prevalent scenario in social decision making.” We show that in this case, constant distortion can be achieved with queries that are independent of $n$. Thus even in large electorates, a small number of queries suffice to obtain constant distortion.

\subsection{Our Results}

We assume throughout that $n$ is $\Omega(m^2 \log^2 m)$, and that valuations are normalised to be unit sum. We note that the unit sum normalisation assumption is common in the literature on distortion (e.g.~\cite{AmanatidisBFV21, BoutilierCHLPS15, EbadianKP022}). As our first result, we show that a simple mechanism that for any $\epsilon \in (0,1/2]$, obtains expected distortion $(1+\epsilon)$ in at most $O(m^2 \log m / \epsilon^2)$ total queries. The algorithm does not require the ordinal ranking of the voters (i.e., it is rank-oblivious), and is non-adaptive. It uniformly samples a set of $O(m^2 \log m / \epsilon^2)$ voters and a uniformly random candidate for each voter, and queries the cardinal utility of the voter for this candidate. Thus, the algorithm avoids nearly all of the drawbacks of earlier mechanisms: it is non-adaptive, rank-oblivious, requires at most one query per voter in expectation, and obtains near-optimal distortion.

Next, we show that this bound on the number of queries is nearly tight in both $m$ and $\epsilon$, even for randomized adaptive mechanisms that are rank-oblivious. We show that any randomized adaptive mechanism that does not use the ordinal rankings of the voters requires $\tilde{\Omega}(m^2)$ cardinal queries to obtain constant distortion and $\tilde{\Omega}(m^2/\epsilon^2)$ queries for $1+\epsilon$ distortion for any small $\epsilon$. Thus our upper bound on the number of queries is nearly tight.

Can we do better if we are given the ordinal information? We first study a mechanism similar to our uniform sampling mechanism for cardinal queries, but that is additionally given the ordinal information. In particular the cardinal queries are independent of the ordinal rankings. We call such a mechanism \emph{rank-aware}, and show that even here, the lower bound of $\Omega(m^2)$ queries applies for constant distortion. 

We then consider mechanisms that are given the ordinal rankings, and are allowed ranking-dependent cardinal queries. We term these \emph{rank-sensitive} mechanisms, and show that we can indeed utilise the ordinal information to reduce the number of queries by almost a factor of $m$. We show that for any $\epsilon \in (0,1]$, a harmonic importance sampling algorithm that uniformly samples a set of $\O(m \log m \log (m/\epsilon)/\epsilon^2)$ voters, and for each voter samples a candidate with probability inversely proportional to the rank, obtains a distortion of $(1+\epsilon)$. We note that while the algorithm indeed uses the ordinal information, it is still oblivious of previous queries.

Finally, we again show that the number of queries in this case is nearly tight, again in both $m$ and $\epsilon$. That is, we show that any randomized mechanism, possibly adaptive, and given the ordinal rankings of the voters, must make $\Omega(m)$ queries to obtain any constant distortion and $\Omega(m/\epsilon^2)$ for $(1+\epsilon)$ distortion.

\subsection{Technical overview.}
One of our key technical contributions is to relate the problem of distortion minimization with \emph{best-arm identification} (BAI) in multi-armed bandits (MABs)~\cite{AudibertBM10,BubeckMS09,KaufmannCG16,MannorT04}. At a high level, in BAI an agent is presented with $K$ arms. Each arm $i$ when pulled gives a reward from an unknown distribution with mean $\mu_i$. The agent thus gets a stochastic reward on pulling each arm, and the goal is to identify the arm with the highest mean, with few samples. We view each candidate as an arm. Querying the utility of a uniformly random voter for a candidate $j$ produces a sample whose expectation is candidate $j$'s normalized social welfare, $\operatorname{SW}(j)/n\in[0,1]$, which we regard as the mean of that candidate. 

Designing a mechanism with distortion at most $1+\epsilon$ reduces to identifying an arm whose mean is within a \emph{multiplicative factor} $1+\epsilon$ of the largest mean. This however is one of the points where our work differs from BAI, since existing BAI algorithms are typically designed either to identify the exact best arm or to return an arm that is near-optimal with respect to \emph{additive} error. Moreover, the unit-sum valuations imply that the samples from a voter are not independent, and the per-sample information increases with the number of samples. Further, the available ordinal information for rank-sensitive mechanisms has no counterpart in BAI, and we require new sampling and estimation techniques for this case. 



Our first upper bound is based on simple uniform sampling: we pick a uniformly random voter $i$ and candidate $j$, and query the utility $v_{ij}$. However to obtain sharp bounds on the number of samples required, we require sharper concentration bounds than those obtained through standard techniques such as Chernoff bounds.  Our second upper bound uses the ordinal rankings of the voters, and combines ideas from \emph{importance sampling} with harmonic weights used in previous papers (e.g.,~\cite{BhaskarDG18,BoutilierCHLPS15}).
 
Our lower bounds are significantly more complicated, and build on techniques in BAI as mentioned. For mechanisms that are rank-oblivious (i.e., do not have access to the ordinal rankings), our lower bound constructs $m+1$ distributions $P_0, \ldots, P_m$ over instances. Each instance is binary-valued (thus each voter has value 1 for exactly one candidate). In instance $P_j$ for $j > 0$, candidate $j$ has the largest social welfare in expectation, and minimizing distortion reduces to identifying the distribution. We address this by analyzing the posterior distribution after each adaptive query and bounding the resulting information gain via information  theoretic techniques. For rank-sensitive mechanisms, that use the ordinal rankings, we give a direct, nontrivial reduction from known results in BAI. We note that while our upper bound mechanisms are non-adaptive, our lower bounds in fact hold for adaptive mechanisms as well.

One salient point about our upper bound mechanisms is that they allow a clean separation of information elicitation and aggregation. Indeed, since our mechanisms are non-adaptive, instead of queries one may assume that they are simply provided the information from the cardinal queries, and the ordinal rankings if required. The aggregation step in both upper bound mechanisms is simple and deterministic, returning the candidate with the highest sample mean (weighted appropriately for the harmonic importance sampling mechanism).

\subsection{Other Related Work}

We focus on work in distortion in voting. A survey of work prior to 2021 is presented by Anshelevich et al.~\cite{AnshelevichFSV21}. Caragiannis and Fehrs study a stochastic model where the value of each agent for each candidate is drawn independently from a common distribution, giving rise to impartial culture electorates~\cite{CaragiannisF24}. They define a different notion of distortion called average distortion, and show that any ordinal mechanism has average distortion $\Omega(m)$, while a randomized mechanism that makes a single query per agent has roughly $O(\log m)$ distortion.  

Related to cardinal queries, other papers have also studied the distortion in mechanisms where, in addition to the ordinal rankings, the voter intensities or preference strengths for each pair of candidates are also approximately known. That is, for each voter $i$ and each pair of candidates $j$, $j'$, the mechanism additionally knows if the ratio $v_{ij}/v_{ij'}$ exceeds a threshold. When voters and candidates are embedded in a metric space, even with voter intensities, no deterministic mechanism can achieve distortion better than $\sqrt{2}$, and a deterministic mechanism with distortion 2 is known~\cite{AbramowitzAZ19}.  Also related to this is the concept of decisiveness, which requires that for every voter, the utility for the top-ranked candidate exceeds her utility for the next candidate by at least a factor $\alpha$~\cite{AnshelevichP17}.

A somewhat different objective studied in the literature is to minimize the number of bits of information that \emph{each voter} conveys to the mechanism. Using tools from communication complexity and streaming algorithms, this work establishes upper and lower bounds of $\tilde{\theta}(m/d)$ and $\tilde{\theta}(m/d^3)$ on the number of bits required for distortion $d$, for deterministic and randomized mechanisms respectively~\cite{MandalP0W19,MandalSW20}. We note that these bounds are on the number of bits per voter. These mechanisms operate by asking each voter to submit an approximate version of their utility for each candidate, and are hence very different from our mechanisms.

Lower bounds are known for \emph{truthful} ordinal and cardinal mechanisms, i.e., voters have no incentive to misreport their  preferences~\cite{BhaskarG18,BhaskarDG18}. Bhaskar et al. show that a simple mechanism that for each voter independently picks a threshold and a candidate, and queries if the cardinal value of the voter for the candidate exceeds the threshold, gets near-optimal distortion~\cite{BhaskarDG18}. Their bounds are much weaker than ours, and they do not present any lower bounds.

We note that one key distinction between our mechanisms and much previous work on distortion with cardinal queries is that prior work requires that every voter is queried. In contrast, our mechanisms query only a small, randomly selected subset of the voters. 

Finally, as described previously, our upper and lower bounds build on techniques from best-arm identification in bandit optimization.

\paragraph{AI disclosure:} No AI tools were used in developing the proofs presented in this paper. We used Claude and Chatgpt for proofreading the paper.

\section{Preliminaries}
\label{sec:preliminaries}

A voting instance  $\mcI$ consists of a set of $n$ voters $\mcV$ and set of $m$ candidates $\mcC$. Each voter $i \in \mcV$ has nonnegative cardinal utility $v_{ij}$ for candidate $j \in \mcC$. We assume the utilities are unit-sum, and thus for all voters $i$, $\sum_{j \in \mcC} v_{ij} = 1$. Each voter consequently has a strict ranking $\succ_i$ over the candidates, with $j \succ_i j'$ only if $v_{ij} \ge v_{ij'}$. Ties are broken arbitrarily but uniformly. The social welfare $\sw(j)$ of a candidate $j \in \mcC$ is the sum of the utilities of the voters $\sum_{i \in \mcV} v_{ij}$. 

A mechanism $\mcM$ in our setting is a possibly randomized algorithm that has access to a value-query oracle that takes as input a voter $i \in \mcV$ and a candidate $j \in \mcC$ and returns the cardinal utility $v_{ij}$. The mechanism may additionally have as input the ordinal rankings of the voters over the candidates. For an instance $\mcI$, the mechanism outputs a distribution $\mcM(\mcI)$ over the set of candidates. We will use the terms \emph{mechanism} and \emph{algorithm} interchangeably. 

The distortion of a mechanism $\mcM$ is the worst-case ratio over all instances $\mcI$, of the ratio of the optimal social welfare, to the expected social welfare of the mechanism, i.e.,

\[
\text{dist}(\mcM) = \displaystyle \sup_{\mcI} \frac{\max_{j \in \mcC} \sw(j)}{\E_{j \sim \mcM(\mcI)}[\sw(j)]} \, .
\]

Our upper and lower bounds use various concentration bounds (including the Chernoff, Hoeffding, and Bernstein inequalities), as well as a number of results from information theory. In the supplementary material we provide a short description of these results and techniques.

We classify mechanisms along two dimensions: how they use the voters' ordinal rankings and how they choose their cardinal queries.

\begin{definition}[Rank-oblivious mechanism]
    A mechanism $\mathcal M$ is rank-oblivious if it has no access to the voters' ordinal rankings. Its choice of cardinal queries and its output may depend on its internal randomness and on the answers to its cardinal queries.
\end{definition}

\begin{definition}[Rank-sensitive mechanism]
    A mechanism $\mcM$ is \emph{rank-sensitive} if it uses the voters' ordinal rankings to choose its cardinal queries, determine its output, or both.
\end{definition}

\begin{definition}[Non-adaptive mechanism]
    A mechanism $\mcM$ is \emph{non-adaptive} if it fixes its entire list of cardinal queries before receiving any answers. The list may depend on its internal randomness and, if the mechanism is rank-sensitive, on the voters' ordinal rankings.
\end{definition}

\begin{definition}[Adaptive mechanism]
    A mechanism $\mcM$ is \emph{adaptive} if its choice of the next cardinal query can depend on the answers to earlier queries.
\end{definition}
\listoffixmes

\section{Rank-Oblivious Mechanisms}
\label{sec:rank-oblivious}

In this section, we give upper and lower bounds on the number of cardinal queries for rank-oblivious mechanisms, that are not given the ordinal rankings of the voters. We show nearly tight bounds of $\tilde{\Theta}(m^2)$ on the number of queries required to obtain constant distortion. We note that our bound does not depend on the number of voters; thus even in large elections, the number of cardinal queries made is small. Our upper bound mechanism in this case is simple, based on uniform sampling: we uniformly choose a voter $i$ and a candidate $j$, and query $v_{ij}$. Thus our mechanism is \emph{oblivious} of past information, and in fact could even be provided a priori to our algorithm, thus removing the need for any queries. Our lower bound, on the other hand, holds for rank-oblivious \emph{adaptive} mechanisms as well, that may adapt queries based on past information (but do not have access to the ordinal rankings). 

\subsection{A uniform sampling mechanism}
\label{sec:uniform-sampling}

Algorithm~\ref{alg:oblivious} presents our mechanism.\footnote{As stated, a voter could be queried multiple times by our mechanism. However, we could also select a random subset of $k = \frac{100m^{2}\log m}{\epsilon^2}$ voters, and for each voter, query exactly one uniformly chosen candidate. We leave a formal technical analysis of this for the full version.}

\begin{algorithm}
\caption{\textsc{Oblivious-Query}$(k)$}
\label{alg:oblivious}
\begin{algorithmic}
\For{$\ell = 1,\ldots,k$}
    \State Sample a voter $I_\ell \sim \mathrm{Unif}[\mcV]$ independently.
    \State Sample a candidate $J_\ell \sim \mathrm{Unif}[\mcC]$ independently.
    \State Query $v_{I_\ell,J_\ell}$.
\EndFor

\For{$j = 1,\ldots,m$}
    \State
    \[
    \hat{\mu}_j
    \leftarrow
    \frac{m}{k}
    \sum_{\ell=1}^{k}
    v_{I_\ell,j}\,
    \mathbf{1}\{J_\ell=j\}.
    \]
\EndFor

\State \Return $\hat{\jmath}
\in
\arg\max_{j\in[m]}
\hat{\mu}_j,$
breaking ties arbitrarily.
\end{algorithmic}
\end{algorithm}

For our analysis, we will use the following one-sided Bernstein inequality~\cite{vershynin2018high}.

 \begin{restatable}[Bernstein's inequality]{fact}{bernstein}
\label{fact:bernstein}
Let $Y_1,\dots,Y_k$ be i.i.d.\ random variables with $\E[Y_\ell]=0$, $|Y_\ell| \le b$ almost surely, and $\Var(Y_\ell)\le v$. Then for every $t>0$,
\[
  \Pr  \left[\sum_{\ell=1}^{k} Y_\ell \ge kt\right]
  \le
  \exp\left(-\frac{k\,t^{2}}{2v + \tfrac{2}{3}\,b\,t}\right).
\]
\end{restatable}

\begin{restatable}{theorem}{obliviousub}
\label{thm:oblivious-ub}
For every $n$, every $m\ge 2$, $\epsilon\in(0,\frac{1}{2}]$, and every unit-sum profile, Algorithm~\ref{alg:oblivious} with $k = \frac{100m^{2}\log m}{\epsilon^2}$ queries outputs $\jhat$ with
\[
  \Pr \left[\sw(\jhat) \ge (1-\epsilon)\sw^{*}\right]  \ge  1 - \frac{1}{m}.
\]
In particular its distortion is at most $(1+\epsilon)$.
\end{restatable}
For any candidate $j\in[m]$, we define $\mu_j = \frac{\sw(j)}{n}$ $\in [0,1]$ as the \emph{normalized welfare}. Let $j^{*} \in \argmax_j \mu_j$, and write $\sw^{*} = \sw(j^{*})$, $\mu^{*} = \mu_{j^{*}}$.

Now, fix a valuation profile, and for a candidate $j$, define the per-query observation
\[
  Z_{\ell,j} = v_{I_\ell,\,j} \ind{J_\ell = j},
  \qquad \ell = 1,\dots,k,
\]
and $\hat{\mu}_j = \frac{m}{k}\sum_{\ell} Z_{\ell,j}$.

The next lemma then shows that $\hat{\mu}_j$ is an unbiased estimator of $\mu_j$, and bounds the variance, which will allow us to use Fact~\ref{fact:bernstein}.

 \begin{restatable}[Moments]{lemma}{moments}
\label{lem:moments}
For every candidate $j$,
\begin{enumerate}
  \item $\E[\hat{\mu}_j] = \mu_j$ \emph{(unbiasedness)};
  \item $\Var(m Z_{\ell,j}) \le m\,\mu_j$.
\end{enumerate}
\end{restatable}
 
Fix any $r\in(0,1)$ and call a candidate \emph{bad} if its welfare is below $(1-r)$ times the optimum and define the following
\[
  B_{r}  =  \big\{ j \in \mcC  :  \mu_j < 
  (1-r)\mu^{*} \big\}\qquad \tau_{r} = \left(1-\frac{r}{2}\right)\mu^{*}
\]

The next two lemmas show that, with high probability, (1) each sub-optimal candidate has sample mean below $\tau_r$, while (2) the optimal candidate has sample mean above $\tau_r$. 

 \begin{restatable}[No suboptimal overtake]{lemma}{overtake}
\label{lem:overtake}
\[
  \Pr  \left[\exists\, j\in B_{r}:  \hat{\mu}_j \ge \tau_{r}\right]
   \le  m\exp  \left(-\frac{kr^2}{12m^{2}}\right).
\]
\end{restatable}

\begin{restatable}[Optimal concentrates]{lemma}{opt}
\label{lem:opt}
\[
  \Pr\left[\hat{\mu}_{j^*} < \tau_{r}\right]
   \le  \exp  \left(-\frac{kr^2}{12m^{2}}\right).
\]
\end{restatable}
 
We can now complete the proof of the theorem.
 
\begin{proof}[Proof of Theorem~\ref{thm:oblivious-ub}]
Define the success event
\[
  \mathcal{E} =
  \left\{\hat{\mu}_{j^*} \ge \tau_{r}\right\}
  \cap
  \left\{\hat{\mu}_j < \tau_{r}  ~~ \forall j\in B_{r}\right\}.
\]
Under the event $\mathcal{E}$, the output $\jhat = \argmax_j \hat{\mu}_j$ satisfies $\hat{\mu}_{\jhat} \ge \hat{\mu}_{j^*} \ge \tau_{r}$, so $\jhat \notin B_{r}$; that is, $\mu_{\jhat} \ge (1-r)\mu^{*}$, equivalently $\sw(\jhat)\ge(1-r)\sw^{*}$. By Lemmas~\ref{lem:overtake} and~\ref{lem:opt} and  the union bound,
\begin{eqnarray*}
 \Pr[\sw(\jhat)<(1-r)\sw^{*}]\le  \Pr[\mathcal{E}^{c}] 
   \le  (m+1)\, e^{-kr^2/(12 m^{2})}.
\end{eqnarray*}
Let, $R = 1 - \sw(\jhat)/\sw^{*}$. Hence, for every $r\in(0,1)$, $\Pr[R^2>r]=\Pr[R>\sqrt{r}] \le \min\{1,(m+1)e^{-kr/(12m^2)}\}$. Let $r_0=12m^2\log(m+1)/k$, so that $(m+1)e^{-kr_0/(12m^2)}=1$. Since $0\le R\le 1$, the expectation of $R^2$ can be computed as follows.
\begin{align*}
  \E[R^2]
  &= \int_0^1 \Pr[R^2>r]\,dr \\
  &\le \int_0^\infty \min\{1,(m+1)e^{-kr/(12m^2)}\}\,dr \\
  &= \int_0^{r_0} 1\,dr
     + (m+1)\int_{r_0}^\infty e^{-kr/(12m^2)}\,dr \\
  &= r_0 + \frac{12m^2(m+1)}{k}e^{-kr_0/(12m^2)} \\
  &= \frac{12m^2(\log(m+1)+1)}{k}
   = \frac{12m^2}{k}\bigl(\log(m+1)+1\bigr).
\end{align*}

Now substituting $k = (100m^2\log m)/\epsilon^2$ and using Cauchy–Schwarz inequality, we get $\E[R]\le\sqrt{\E[R^2]}\le2\epsilon/3$. Note that $\E[R]= 1 - \E[\sw(\jhat)]/\sw^{*}$. Therefore, the distortion is at most $(1-2\epsilon/3)^{-1}\le1+\epsilon$ for $0<\epsilon\le1/2$.
\end{proof}

\subsection{A lower bound for adaptive mechanisms}
\label{sec:oblivious-lb}
We now show a nearly-tight lower bound that applies to rank-oblivious adaptive mechanisms.

\begin{theorem}\label{thm:main}
\label{thm:value-query-lower-simple-2}
Fix a constant $c>1$. There is a constant $C_c$ (that depends on $c$) such that  for all sufficiently large $m$ and all $n\ge C_c\,m\log m$, every randomized adaptive
rank-oblivious algorithm that has distortion at most $c$ on every unit-sum valuation profile
must make at least
\[
 \Omega\!\left(\frac{m^2}{c^2(c-1)^2\,\log m}\right)
\]
queries in the worst case. 
\end{theorem}

\begin{proof}[Proof outline]
Suppose that there exists an algorithm $\mathcal A$ that uses at most $q$ queries and has distortion at most $c$ on every unit-sum profile.

We construct a family of distributions over valuation profiles consisting of $m$ distributions. We will eventually show that algorithm $\mathcal A$ cannot have distortion at most $c$ on every instance drawn from one of these distributions unless $q = \Omega\!\left(\frac{m^2}{c^2(c-1)^2\,\log m}\right)$. We use 
 $\kldiv(p,q)$ to denote the Kullback-Leibler (KL) divergence between two Bernoulli distributions with parameters $p$ and $q$:
$
\kldiv(p,q)= p\log\frac pq+(1-p)\log\frac{1-p}{1-q}.$

Let $\alpha=4(c-1)$. For each $h\in[m]$, let $P_h$ be a distribution on $[m]$ defined as:
\begin{align*}
P_h(h)=\frac{1+\alpha}{m+\alpha},
\qquad
P_h(j)=\frac{1}{m+\alpha}
\quad\text{for every }j\ne h.
\end{align*}
Given $P_h$, a unit-sum valuation profile is constructed as follows. For each voter $i\in[n]$, let $X_i\sim P_h$ independently, where $X_i\in[m]$, and set $v_{ij}=\mathbf 1\{X_i=j\}$ for every $j\in[m]$. In other words, each voter's utility vector corresponds to an independent sample from $P_h$. For the purpose of analysis, we also consider the uniform distribution $P_0 = (1/m,\dots,1/m)$ on $[m]$ and valuation profile generated in similar way.

We restrict attention to inputs drawn from the above distributions, since we will show the required lower bound on one such instance. We may assume without loss of generality that the algorithm never queries the same entry twice, never makes another query in a row after observing its unique entry of value one (as others get fixed to $0$) and finally never queries the last remaining entry in a row  after observing $m-1$ $0$'s in a row (as the last one gets fixed to $1$). Indeed, all such answers are already determined and can be simulated without making additional queries.

Let $\mathsf T$ denote the complete transcript, including the internal random seed of the algorithm, all query-answer pairs, and the final output. Let $\mathcal F_{t-1}$ denote the transcript immediately before the $t$-th query. Conditional on $\mathcal F_{t-1}$, the identity of the next query is fixed. Equivalently, $\mathsf T$ can be viewed as the natural decision tree induced by $\mathcal A$, and $\mathcal F_{t-1}$ specifies the random node of this tree reached after the first $t-1$ queries. Let  $P_0^{\mathsf T}$ and $P_h^{\mathsf T}$ be the distributions induced on the final transcript (or equivalently on the leaves of the decision tree) if the algorithm $\mathcal{A}$ runs on input generated from $P_0$ and $P_h$ respectively. $Y_t\in\{0,1\}$ is the answer to the $t$-th query.
Therefore, the KL chain rule gives, for every $h\in[m]$,
\begin{align*}
&D_{\mathrm{KL}}\left(P_0^{\mathsf T}\middle\|P_h^{\mathsf T}\right)=\\&
\mathbb E_0\left[
\sum_{t=1}^{Q}
\operatorname{kl}\left(
P_0(Y_t=1\mid\mathcal F_{t-1}),
P_h(Y_t=1\mid\mathcal F_{t-1})
\right)
\right],
\end{align*}
where $Q\le q$ is the number of queries,  $P_0(Y_t=1\mid\mathcal F_{t-1})$ and $
P_h(Y_t=1\mid\mathcal F_{t-1})$ are the probability of $Y_t =1$ conditioned on the transcript $\mathcal F_{t-1}$ under $P_0$ and $P_h$ respectively and expectation is calculated under $P_0$. 

The following lemma then gives an upper bound on the KL-divergence in terms of the number of queries.

\begin{restatable}{lemma}{sumhbound}
    \label{lem:sum_h_bound}
    Let $H_m=\sum_{r=1}^m 1/r=\Theta(\log m)$. We have
    \begin{align*}
&\sum_{h=1}^mD_{\mathrm{KL}}\left(P_0^{\mathsf T}\middle\|P_h^{\mathsf T}\right) = \\&
\mathbb E_0\left[\sum_{t=1}^{Q}\sum_{h=1}^m\operatorname{kl}\left(P_0(Y_t=1\mid\mathcal F_{t-1}),P_h(Y_t=1\mid\mathcal F_{t-1})\right)\right] \le \\&
 \frac{\alpha^2 H_m}{m}q. 
\end{align*}
\end{restatable}

The next two lemmas show a lower bound on the accuracy of any mechanism with distortion $c$, and then a lower bound on the KL-divergence in terms of this accuracy. 

\begin{restatable}{lemma}{distortionbestarm}
    \label{lem:distortion->best arm}
    Suppose algorithm $\mathcal{A}$ has distortion $c$ on every unit-sum profile. There is a constant $C_c$ so that for $n \ge C_c m \log m$, for every $h \in [m]$,  the algorithm $\mathcal{A}$ returns $h$ with probability at least $\frac{19}{40c}$ if run on input generated from $P_h$.
\end{restatable}

\begin{restatable}{lemma}{distortionaverageargument}
    \label{lem:distortion-average-argument}
If there is a constant $s>0$ with $P_h(\jhat=h)\ge s$ for every $h\in[m]$, then for all
$m\ge 4/s$,
\[
\sum_{h=1}^{m}\KL{\PT{0}}{\PT{h}} \ge \frac{m\,s^2}{4}.
\]
\end{restatable}

We can now complete the proof of the theorem. Suppose $A$ has distortion at most $c$ on every unit-sum valuation instance, and makes at most $q$ queries. By
Lemma~\ref{lem:distortion->best arm} (using $n\ge C_c m\log m$), for every
$h\in[m]$,
\[
P_h(\jhat=h) \ge s = \frac{19}{40c} > 0 .
\]
Applying Lemma~\ref{lem:distortion-average-argument}, assuming sufficiently large $m$,
\[
\frac{m\,s^2}{4} \le \sum_{h=1}^m\KL{\PT{0}}{\PT{h}}.
\]
Combining with the KL upper bound of Lemma~\ref{lem:sum_h_bound}, with $\alpha=4(c-1)$ as defined,
\[
\frac{m\,s^2}{4} \le \frac{\alpha^2 H_m}{m}\,q \, \quad \text{or} \quad q \ge \frac{m^2 s^2}{4\,\alpha^2 H_m}.
\]
Substituting $s=\tfrac{19}{40c}$, $\alpha=4(c-1)$ and $H_m=\Theta(\log m)$,
\[
q \ge \frac{m^2\,(19/40c)^2}{4\cdot 16(c-1)^2\,H_m}
 = \Omega\!\left(\frac{m^2}{c^2(c-1)^2\log m}\right). \qedhere
\]
\end{proof}

\subsection{A lower bound for uniform sampling with ordinal rankings}
\label{sec:single-query-lb}

Recall that Algorithm~\ref{alg:oblivious} uses uniform sampling to achieve distortion $1+\epsilon$ with
$\mathcal{O}(\frac{m^{2}}{\epsilon^{2}}\log m)$ queries. What if, \emph{following} the uniform sampling procedure, the mechanism is given the ordinal rankings --- would this allow constant distortion with fewer samples? That is, the sampling procedure remains unchanged: the mechanism uniformly picks a voter $i$ and a candidate $j$, and queries $v_{ij}$. After the sampling is complete, the mechanism additionally receives the ordinal rankings of the voters. We call such a mechanism a \emph{rank-aware} mechanism. Is there a clever way for a rank-aware mechanism to combine the cardinal information obtained with the ordinal information, to get constant distortion with fewer queries? We show that \emph{even in this case}, our upper bound is nearly tight: for constant distortion, $\Omega(m^2)$ cardinal queries are still required. 

\begin{restatable}{theorem}{rankawaretheorem}
\label{thm:lb-oblivious}
    For any constant $\alpha > 1$ and sufficiently large $m$ and $n$, every rank-aware mechanism that has distortion $\alpha$ must make $\Omega(m^2)$ queries.

\end{restatable}

\section{Rank-Sensitive Mechanisms}
\label{sec:rank-sensitive}

In this section, we assume that the ordinal ranking of every voter is available to the mechanism, and show nearly tight bounds of $\tilde{\Theta}(m)$ on the number of queries required for constant distortion. As before, our upper bound is for a non-adaptive mechanism, that fixes the query distribution a priori (depending on the ordinal information), while the lower bound is for adaptive mechanisms. We also assume unit-sum valuations: for every voter $i\in \mcV$, $\sum_{j=1}^m v_{ij}=1$. Let $\pi_i(r)$ denote the candidate ranked at position $r$ by voter $i$, and let $r_i(j)$ denote the rank of candidate $j$ in voter $i$'s ranking. Since voter $i$ ranks at least $r_i(j)$ candidates at least as highly as candidate $j$, the unit-sum assumption implies
$r_i(j)v_{ij}\le 1$. We use $H_m=\sum_{r=1}^m1/r$ for the harmonic sum. 

For every candidate $j$, let $\mu_j=\operatorname{SW}(j)/n$, and let $\mu^\star=\max_j\mu_j$. Since $\sum_j\mu_j=1$, we have $\mu^\star\ge 1/m$.

\subsection{An upper bound via harmonic importance sampling}
\label{sec:importance-sampling}

The mechanism (\Cref{alg:harmonic-importance}) samples a rank according to the harmonic distribution and uses the resulting value query to construct an unbiased welfare estimator.

\begin{algorithm}[t]
\caption{Harmonic importance sampling}
\label{alg:harmonic-importance}
\begin{algorithmic}[1]
\Require Ordinal profile $(\pi_i)_{i\in[n]}$ and accuracy parameter $\epsilon\in(0,1]$
\State Set $L=\log(8m/\epsilon)$ and $T=\left\lceil 512mH_mL/\epsilon^2\right\rceil$.
\State Initialize $S_j=0$ for every $j\in[m]$.
\For{$t=1,\ldots,T$}
    \State Sample a voter $I_t$ uniformly from $[n]$.
    \State Sample a rank $R_t\in[m]$ according to $\Pr(R_t=r)=1/(H_mr)$.
    \State Let $J_t=\pi_{I_t}(R_t)$ and query $v_{I_tJ_t}$.
    \State Update $S_{J_t}\gets S_{J_t}+H_mR_tv_{I_tJ_t}$.
\EndFor
\State For every $j\in[m]$, set $\widehat\mu_j=S_j/T$.
\State Output $\jhat\in\arg\max_{j\in[m]}\widehat\mu_j$.
\end{algorithmic}
\end{algorithm}

\begin{theorem}
\label{thm:ordinal-upper}
For every $\epsilon\in(0,1]$, Algorithm~\ref{alg:harmonic-importance} uses
$O\left(\frac{m\log m}{\epsilon^2}\log\frac{m}{\epsilon}\right)$
value queries and has distortion at most $1+\epsilon$.
\end{theorem}

\begin{proof}
Fix a candidate $j$. For every round $t$, define
\[
X_{t,j}
=
H_mR_tv_{I_tj}\mathbf 1\{J_t=j\}.
\]
Then $\widehat\mu_j=\frac{\sum_{t=1}^TX_{t,j}}{T}$. We first calculate its expectation. Conditional on choosing voter $i$, candidate $j$ is selected exactly when $R_t=r_i(j)$, which occurs with probability $1/(H_mr_i(j))$. Therefore,
\[
\mathbb E[X_{t,j}]
=
\frac1n\sum_{i=1}^n
\frac{1}{H_mr_i(j)}
H_mr_i(j)v_{ij}
=
\frac1n\sum_{i=1}^nv_{ij}
=
\mu_j.
\]
Thus, $\widehat\mu_j$ is an unbiased estimator of $\mu_j$.

Whenever $J_t=j$, we have $R_tv_{I_tj}\le1$ (as $r_i(j)v_{ij}\le 1$). Hence, $0\le X_{t,j}\le H_m$.
Moreover,
\[
\begin{split}
\mathbb E[X_{t,j}^2]
&=
\frac1n\sum_{i=1}^n
\frac{1}{H_mr_i(j)}
\left(H_mr_i(j)v_{ij}\right)^2\\
&=
\frac{H_m}{n}\sum_{i=1}^nr_i(j)v_{ij}^2
\le
\frac{H_m}{n}\sum_{i=1}^nv_{ij}
=
H_m\mu_j,
\end{split}
\]
where the inequality again follows from $r_i(j)v_{ij}\le1$.

Bernstein's inequality  implies that for any $j \in \mcC$, we have
\[
\Pr\left(
|\widehat\mu_j-\mu_j|
>
\sqrt{\frac{2H_m\mu_jL}{T}}
+
\frac{2H_mL}{3T}
\right)
\le
2e^{-L}
=
\frac{\epsilon}{4m}.
\]
By a union bound, with probability at least $1-\epsilon/4$, we have $|\widehat\mu_j-\mu_j| \le \sqrt{\frac{2H_m\mu_jL}{T}}+\frac{2H_mL}{3T}$ for all $j \in \mcC$. Denote this event by $\mathcal E$.

From the choice of $T$, we have $H_mL/T\le\epsilon^2/(512m)$. Therefore, on $\mathcal E$,
\[
\sqrt{\frac{2H_m\mu_jL}{T}}
\le
\frac{\epsilon}{16}\sqrt{\frac{\mu_j}{m}}
\le
\frac{\epsilon}{32}\left(\mu_j+\frac1m\right),
\]
where the last inequality follows from the arithmetic-geometric mean inequality. Furthermore,
\[
\frac{2H_mL}{3T}
\le
\frac{\epsilon^2}{768m}
\le
\frac{\epsilon}{32m}.
\]
Thus, on $\mathcal E$ we have, simultaneously for every candidate $j$,
\begin{align} \label{inq:mean-est}
|\widehat\mu_j-\mu_j|
\le
\frac{\epsilon}{16}\left(\mu_j+\frac1m\right).
\end{align}
Let $j^\star\in\arg\max_j\mu_j$. Since $\mu^\star\ge1/m$, (\ref{inq:mean-est}) gives
\[
\widehat\mu_{j^\star}
\ge
\mu^\star-\frac{\epsilon}{16}\left(\mu^\star+\frac1m\right)
\ge
\left(1-\frac{\epsilon}{8}\right)\mu^\star.
\]
For the candidate $\jhat$ selected by the algorithm, (\ref{inq:mean-est}) gives
\[
\widehat\mu_{\jhat}
\le
\left(1+\frac{\epsilon}{16}\right)\mu_{\jhat}
+
\frac{\epsilon}{16m}
\le
\left(1+\frac{\epsilon}{16}\right)\mu_{\jhat}
+
\frac{\epsilon}{16}\mu^\star.
\]
Since $\widehat\mu_{\jhat}\ge\widehat\mu_{j^\star}$, we have
\[
\left(1+\frac{\epsilon}{16}\right)\mu_{\jhat}
\ge
\left(1-\frac{3\epsilon}{16}\right)\mu^\star.
\]
Consequently,
\[
\frac{\mu_{\jhat}}{\mu^\star}
\ge
\frac{1-3\epsilon/16}{1+\epsilon/16}
=
1-\frac{\epsilon/4}{1+\epsilon/16}
\ge
1-\frac{\epsilon}{4}.
\]

 Since $\Pr(\mathcal E)\ge1-\epsilon/4$, 
\[
\mathbb E[\mu_{\jhat}]
\ge
\left(1-\frac{\epsilon}{4}\right)^2\mu^\star.
\]
For every $\epsilon\in(0,1]$, $(1+\epsilon)\left(1-\frac{\epsilon}{4}\right)^2-1\ge0$. Thus, $(1-\epsilon/4)^2\ge1/(1+\epsilon)$, and hence $\mathbb E[\mu_{\jhat}]\ge\mu^\star/(1+\epsilon)$. This proves that the distortion is at most $1+\epsilon$.
\end{proof}


\subsection{Two lower bounds on the sample complexity}
\label{sec:sensitive-lb}

We present two lower bounds for distortion $\alpha>1$. Firstly, we give an $\Omega(m/\alpha^2)$ bound that applies for every $\alpha\le\sqrt{m}/8$. For this, our lower bound instance is a modification of the construction used to establish the $\Omega(\sqrt{m})$ distortion lower bound in \citep{BoutilierCHLPS15} with only ordinal information. We leave the details for the appendix.

\begin{restatable}{theorem}{ordinalalphalower}
\label{thm:ordinal-alpha-lower}
Let $m\ge64$, $n\ge m$, and $1\le\alpha\le\sqrt{m}/8$. Every randomized adaptive value-query algorithm that has distortion at most $\alpha$ on every unit-sum valuation profile  must make $\Omega(m/\alpha^2)$ queries in the worst case, even when the complete ordinal profile is given.
\end{restatable}

We next show an $\Omega(m/\epsilon^2)$ lower bound for distortion
$1+\epsilon$, for every $\epsilon\in(0,1/32)$.

\begin{restatable}{theorem}{ordinalepsilonlower}
\label{thm:ordinal-epsilon-lower}
There exist universal constants $C,c>0$ such that the following holds.
Let $m\ge12$, $\epsilon\in(0,1/32)$, and
$n\ge C m\log(m)/\epsilon^2$. Every randomized adaptive value-query
algorithm that has distortion at most $1+\epsilon$ on every unit-sum
profile, even when the complete ordinal profile is given, must make
at least $c m/\epsilon^2$ value queries in the worst case.
\end{restatable}

We use the following consequence of the testing bound of Mannor and
Tsitsiklis~\cite[Lemma~4, pp.~628--629]{MannorT04}.

\begin{proposition}[Biased-coin identification]
\label{prop:biased-coin}
Let $m\ge12$ and $\gamma\in(0,1/2)$. Consider $m$ coins $C_1,\dots,C_m$. One unknown coin $C_h$ (where $h \in [m]$) has heads probability $1/2+\gamma$, and every other coin
has heads probability $1/2$. Any randomized adaptive algorithm that identifies $C_h$ with probability at least $2/3$ for every $h\in[m]$ must use at least $m/(400\gamma^2)$ coin tosses in the worst case.
\end{proposition}
\begin{proof}[Proof of Theorem~\ref{thm:ordinal-epsilon-lower}]
Fix $m,n,\epsilon$ as in the theorem. Let $\mathcal A$ be any
randomized adaptive algorithm with distortion at most $1+\epsilon$ on every unit-sum profile, and let $q$ be its worst-case number of value queries. Set $\gamma=16\epsilon\in(0,1/2)$. We use $\mathcal A$ to identify the biased coin using at most $q$ tosses.

First suppose that $m$ divides $n$. Let $b=n/m$ and partition the voters into $m$ blocks $B_1,\ldots,B_m$, each of size $b$. For every $j\in[m]$, fix an ordering $B_j=\{i_{j,1},\ldots,i_{j,b}\}$. Associate voter $i_{j,s}$ with an independent outcome $Z_{j,s}$ of coin $C_j$. If $Z_{j,s}=H$, this voter assigns utility $1$ to candidate $j$ and $0$ to every other candidate. If $Z_{j,s}=T$, the voter assigns utility $1/m$ to every candidate. Thus every voter has
a unit-sum valuation vector.

All voters in $B_j$ are given the same fixed ordinal ranking, with candidate $j$ first and the remaining candidates in a fixed order. This ranking is consistent with both possible valuation vectors, so the entire ordinal profile is fixed independently of the coin outcomes.\footnote{If distinct utilities are required, replace each voter's vector $v_i$ by $(1-\eta)v_i+\eta w_i$, where $w_i$ is a fixed strictly ordered unit-sum vector inducing the prescribed ranking. The welfare inequality below is strict on the good event. Since there are finitely many outcome profiles for fixed $m,n$, a common sufficiently small $\eta>0$ preserves the inequality.}

Give $\mathcal A$ this ordinal profile. When $\mathcal A$ first queries a value of voter $i_{j,s}$, toss $C_j$ once and store the outcome as $Z_{j,s}$. Use this outcome to answer the current query and every subsequent query to the same voter. This exactly simulates the value oracle of the constructed profile. If $\mathcal A$ returns candidate $\widehat{\jmath}$, output coin $C_{\widehat{\jmath}}$. Since each value query requires at most one new toss, the simulation uses at
most $q$ coin tosses on every run.

For arbitrary $n$ (that is,  when $m$ does not divide $n$), take $b=\lfloor n/m\rfloor$, use the same $m$ blocks of size $b$, and give each of the remaining $r=n-mb$ voters utility $1/m$ for every candidate and a fixed ordinal ranking. Queries
to these voters require no coin tosses.

The following claim is proved in the appendix.

\begin{restatable}{clm}{bcireduction}
\label{claim:bcireduction}
For every fixed $h\in[m]$, with probability at least $19/20$, the random unit-sum profile satisfies $\operatorname{SW}(h)/\operatorname{SW}(j)\ge1+4\epsilon$ for every $j\ne h$, where $C_h$ is the biased coin.
\end{restatable}

Now fix any profile satisfying the welfare gap as in Claim \ref{claim:bcireduction}, and let $p$ be the probability, over the internal randomness of $\mathcal A$, that it returns $h$ on this profile. Every other candidate has welfare at most $\operatorname{SW}(h)/(1+4\epsilon)$. The distortion guarantee
of $\mathcal A$ therefore implies 
\begin{equation*}
  p+\frac{1-p}{1+4\epsilon}\ge\frac{1}{1+\epsilon},
  \qquad\text{so}\qquad
  p\ge\frac{3}{4(1+\epsilon)}.
\end{equation*}
Therefore, for every choice of the biased coin $C_h$, the
identification algorithm succeeds with probability at least $\frac{19}{20}\cdot\frac{3}{4(1+\epsilon)}>\frac23$, where we used $\epsilon<1/32$. The algorithm uses at most $q$ tosses, so Proposition~\ref{prop:biased-coin} with $\gamma=16\epsilon$ gives $q \ge \frac{m}{400\gamma^2}= \frac{m}{102400\epsilon^2}$.
\end{proof}

\bibliography{ref}
\bibliographystyle{abbrv}

\newpage
\appendix

\section{Primer on the Concentration Bounds and Information-Theoretic Techniques Used}

Our upper bounds rely on concentration of measure, and our lower bounds on information-theoretic inequalities commonly used in hypothesis testing and multi-armed bandits. For completeness, we collect these here. These results may be found in~\cite{vershynin2018high} and \cite{blm2013} (concentration inequalities), and~\cite{coverthomas2006}
(information-theoretic tools). 

\paragraph*{Bernoulli and binomial distributions.}
A Bernoulli random variable $Y \sim \Ber(p)$ takes value $1$ with probability $p$ and $0$
otherwise, so that $\E[Y] = p$ and $\Var(Y) = p(1-p)$. If $Y_1, \dots, Y_n$ are i.i.d.
$\Ber(p)$, then their sum follows the binomial distribution, $\sum_{i=1}^n Y_i \sim \Bin(n,p)$,
with mean $np$ and variance $np(1-p)$. In the lower bound construction of Sections~\ref{sec:oblivious-lb} and~\ref{sec:sensitive-lb}, each voter's value for a queried candidate is a Bernoulli random variable, and the social welfare
$\mathrm{SW}(j)$ of a candidate is roughly a binomial sum of such indicators.

\paragraph*{Concentration inequalities.}
We mainly use the following three concentration inequalities. The first is used when the summands have small variance, which is precisely our case, due to the unit-sum assumption.
\citep{vershynin2018high, blm2013}.

\begin{fact}[Bernstein's inequality,\citep{vershynin2018high}]
Let $Y_1, \dots, Y_k$ be i.i.d.\ random variables with $\E[Y_\ell] = 0$,
$|Y_\ell| \le b$ almost surely, and $\Var(Y_\ell) \le v$. Then for every $t > 0$,
\[
  \Pr\!\left[\sum_{\ell=1}^k Y_\ell \ge k t\right]
  \;\le\; \exp\!\left(-\frac{k\,t^2}{2v + \tfrac{2}{3}\,b\,t}\right).
\]
\end{fact}

The multiplicative Chernoff bound and Hoeffding's inequality are standard for bounding concentration about the mean.

\begin{fact}[Multiplicative Chernoff bound,~\citep{blm2013}]
Let $S \sim \Bin(n,p)$ with mean $\mu = np$. Then for every $\eta \in (0,1)$,
\[
  \Pr[S < (1-\eta)\mu] \le e^{-\eta^2 \mu / 2},
  \;\;
  \Pr[S > (1+\eta)\mu] \le e^{-\eta^2 \mu / 3}.
\]
\end{fact}


\begin{fact}[Hoeffding's inequality~\citep{blm2013}]
Let $Y_1, \dots, Y_n$ be independent with $Y_\ell \in [a_\ell, b_\ell]$, and
let $S = \sum_{\ell=1}^n Y_\ell$. Then for every $t > 0$,
\[
  \Pr\big[\,S - \E[S] \ge t\,\big] \le
  \exp\!\left(-\frac{2 t^2}{\sum_{\ell=1}^n (b_\ell - a_\ell)^2}\right) \, .
\]

The same bound holds for the lower tail as well. In particular, for $S \sim \Bin(n,p)$ and
$t = n\delta$, this yields $\Pr[|S - np| \ge n\delta] \le 2 e^{-2 n \delta^2}$.
\end{fact}

\paragraph*{Kullback-Leibler (KL) divergence.}
For two distributions $P, Q$ on a common (discrete) space, the
KL-divergence is defined as

\[
  \KL{P}{Q}= \sum_{x} P(x) \log \frac{P(x)}{Q(x)} \ge 0,
\]
with equality if and only if $P = Q$~\citep{coverthomas2006}. For two Bernoulli distributions with parameters
$p, q \in (0,1)$ we write, as in the main body,
\[
  \kldiv(p, q) \;=\; p \log \frac{p}{q} \;+\; (1-p) \log \frac{1-p}{1-q}.
\]
We repeatedly use the following elementary upper bound, which is tight up to constants when
$p$ and $q$ are close:
\begin{fact}[Quadratic bound on Bernoulli KL]
For all $p \in [0,1]$ and $q \in (0,1)$,
\[
  \kldiv(p, q) \;\le\; \frac{(p - q)^2}{q(1 - q)}.
\]
\end{fact}

\paragraph*{Chain rule for KL-divergence.}
Our lower bounds require reasoning about the divergence between the distributions that two different instances induce on the \emph{entire transcript} of the algorithm. The chain rule is commonly used to decompose this transcript-level divergence into a sum of contributions from the queries. If $P$ and $Q$ are two distributions over a sequence
$(Y_1, \dots, Y_Q)$, then the chain-rule for KL-divergence states that
\[
  \KL{P}{Q}
  = \sum_{t=1}^{Q} \E_{P}\!\Big[\KL{P(Y_t \mid F_{t-1})}{ Q(Y_t \mid F_{t-1})}\Big].
\]
where $F_{t-1}$ is the transcript before the $t$-th query and the outer expectation is over
the prefix under $P$~\citep{coverthomas2006}.

\paragraph*{Pinsker and data processing.}
To convert a bound on KL-divergence into a bound on the probability that the
mechanism can distinguish between two instances, we further use Pinsker's inequality and the data processing inequality. First, the data-processing inequality states that applying
any (possibly randomized) map cannot increase the divergence: if $f$ is any function of the
transcript, then $\KL{P_f}{Q_f} \le \KL{P}{Q}$, where $P_f, Q_f$ are the distribution of
$f$ under $P, Q$. If we take $f$ to be the indicator of the mechanism's output, we can then reduce the
transcript-level divergence to a divergence between two Bernoulli distributions. Pinsker's
inequality then lower bounds the divergence by the squared total-variation (TV) distance:
\begin{fact}[Pinsker's inequality]
For any two distributions $P, Q$ on a common space,
\[
  \KL{P}{Q} \;\ge\; 2\, \mathrm{d_{TV}}(P, Q)^2,
\]
where $\mathrm{d_{TV}}(P,Q) = \sup_{A} |P(A) - Q(A)|$ is the total-variation distance.
\end{fact}

For two Bernoulli distributions $\Ber(p)$ and $\Ber(q)$, the TV distance equals
the gap of their means, $\mathrm{d_{TV}} = |p - q|$. Thus inthis case Pinsker's inequality gives
$\kldiv(p, q) \ge 2 (p - q)^2$. Combined with the data-processing inequality, this shows that if
a mechanism outputs the correct instance with sufficiently different probabilities under $P$
and $Q$, then $\KL{P}{Q}$ must be large. Comparing this with the upper bound obtained from the chain-rule  yields the desired lower bound on the number of queries. 

\section{Proof of Theorem~\ref{thm:oblivious-ub}}

\obliviousub*

\moments*
 
\begin{proof}
(1) By independence of $I_\ell$ and $J_\ell$,
\[
  \E[Z_{\ell,j}]
  = \E\left[v_{I_\ell, j}\right]\cdot \Pr[J_\ell = j]
  = \left(\frac{1}{n}\textstyle\sum_i v_{i,j}\right)\cdot \frac1m
  = \frac{\mu_j}{m}
\]
hence $\E[\hat{\mu}_j] = \frac{m}{k}\cdot k \cdot \frac{\mu_j}{m} = \mu_j$.

\medskip
(2) Note that, $\ind{\cdot}^2 = \ind{\cdot}$, therefore,
\[
  \E[Z_{\ell,j}^{2}]
  = \left(\frac{1}{n}\textstyle\sum_i v_{i,j}^{2}\right)\cdot\frac1m
   \le  \frac{\mu_j}{m}
\]
so $\Var(mZ_{\ell,j}) \le \E[(mZ_{\ell,j})^2] = m^{2}\,\E[Z_{\ell,j}^{2}] \le m\,\mu_j$.
\end{proof}

Fix $r\in(0,1)$ and call a candidate \emph{bad} if its welfare is below $(1-r)$ times the optimum and define
\[
  B_{r}  =  \big\{ j \in \mcC  :  \mu_j < 
  (1-r)\mu^{*} \big\}\qquad \tau_{r} = \left(1-\frac{r}{2}\right)\mu^{*}
\]

\overtake*

\begin{proof}
Fix $j\in B_{r}$ and define, $Y_{\ell,j} = mZ_{\ell,j} - \mu_j$. Then for fixed $j$, $Y_{\ell,j}$ are i.i.d. with $\E[Y_{\ell,j}]=0$ by Lemma~\ref{lem:moments}(1), $|Y_{\ell,j}| \le m$, and $\Var(Y_{\ell,j})=\Var(mZ_{\ell,j})\le m\mu_j = v$ by Lemma~\ref{lem:moments}(2). Since $\hat{\mu}_j = \frac1k\sum_\ell (Y_{\ell,j} + \mu_j)$,
\[
  \Pr  \left[\hat{\mu}_j \ge \tau_{r}\right]
  = \Pr  \left[\textstyle\sum_\ell Y_{\ell,j} \ge k\,t\right]
\]
where, $t = \tau_{r} - \mu_j$. Note that, $t \ge  \left(1-\frac{r}{2}\right)\mu^{*} - (1-r)\mu^{*} = \frac{r\mu^{*}}{2}$ and $ t \le \mu^{*}.$
Fact~\ref{fact:bernstein} gives
\[
  \Pr  \left[\hat{\mu}_j \ge \tau_{r}\right]
  \le \exp  \left(-\frac{k\,t^{2}}{2m\mu_j + \tfrac23 m t}\right).
\]
Using, $\mu_j \le \mu^{*}$ and $t \le \mu^{*}$, we get
\begin{eqnarray*}
  2m\mu_j + \tfrac23 mt
   \le  2m\mu^{*} + \tfrac23 m\mu^{*}
   \le  3m\mu^{*},
\end{eqnarray*}
Using, $t \ge \frac{r\mu^{*}}{2}$, i.e. $t^{2}\ge \frac{r^2\mu^{*2}}{4}$, we get
\begin{align*}
  \Pr  \left[\hat{\mu}_j \ge \tau_{r}\right]
  & \le \exp  \left(-\frac{kr^2\mu^{*2}/4}{3 m\mu^{*}}\right)\\
  & = \exp  \left(-\frac{kr^2\mu^{*}}{12m}\right)
  \le \exp  \left(-\frac{kr^2}{12m^{2}}\right)
\end{align*}
where the last step uses $\mu^{*}\ge 1/m$. Now, using union bound over the at most $m$ candidates in $B_{r}$ completes the proof.
\end{proof}

\opt*

\begin{proof}
Now fix $j = j^*$ and  define $Y_{\ell,j} = \mu_j - mZ_{\ell,j}$. Note that the $Y_{\ell,j^*}$ are i.i.d., zero-mean (Lemma~\ref{lem:moments} (1)), satisfy $|Y_{\ell,j^*}| \le m$, and $\Var(Y_{\ell,j^*}) \le m\mu^{*}$ by Lemma~\ref{lem:moments} (2). Using Fact~\ref{fact:bernstein} with $t = (\mu^{*}-\tau_{r}) = \frac{r\mu^{*}}{2}$,
\[
  \Pr\left[\hat{\mu}_{j^*} < \tau_{r}\right]
  = \Pr\big[\textstyle\sum_\ell Y_{\ell,j^*} > kt\big]
  \le \exp  \left(-\frac{kr^2\mu^{*2}/4}{2m\mu^{*} + m\mu^{*}}\right),
\]
Therefore, we get,
\begin{align*}
  \Pr\left[\hat{\mu}_{j^*} < \tau_{r}\right]
  & \le \exp  \left(-\frac{kr^2\mu^{*2}/4}{3 m\mu^{*}}\right)\\ 
  & = \exp  \left(-\frac{kr^2\mu^{*}}{12m}\right)
  \le \exp  \left(-\frac{kr^2}{12m^{2}}\right)
\end{align*}
using $\mu^{*}\ge\frac1m$.
\end{proof}

\section{Proof of Theorem~\ref{thm:main}}

\sumhbound*

We first prove the following claim.

\begin{clm}
    \label{claim:posterior}
    Suppose that at time $t$, the algorithm queries entry $(i,j)$. Let $E_t\subseteq[m]$ be the set of candidates previously queried in row $i$ (all these previous queries must have returned zero). Let $k_t=|E_t|$ and $r_t=m-k_t$. Then
    \begin{enumerate}
        \item $P_0(Y_t=1\mid\mathcal F_{t-1}) = \frac1{r_t}.$
        \item If $h \in E_t$ then $P_h(Y_t=1\mid\mathcal F_{t-1}) = \frac1{r_t}$.
        \item Let $h \not \in E_t$. If $j = h$ then $P_h(Y_t=1\mid\mathcal F_{t-1}) = \frac{1+\alpha}{r_t+\alpha}$. Otherwise (if $j \neq h$) then $P_h(Y_t=1\mid\mathcal F_{t-1}) = \frac1{r_t+\alpha}$.
    \end{enumerate}
\end{clm}

\begin{proof} Suppose that at time $t$, the algorithm queries entry $(i,j)$. Let $E_t\subseteq[m]$ be the set of candidates previously queried in row $i$. All these previous queries must have returned zero. Let  $k_t=|E_t|$ and $r_t=m-k_t$.
Thus, there are $r_t$ candidates that remain possible locations for the unique one in row $i$, and $j\notin E_t$.

Under $P_0$, the random variable $X_i$ was originally uniform over $[m]$. Conditional on $X_i\notin E_t$, it is uniform over the remaining $r_t$ candidates:  for every $\ell\notin E_t$,
\begin{align*}
P_0(X_i=\ell\mid X_i\notin E_t)
=
\frac{P_0(X_i=\ell \text{ and } X_i \not \in E_t)}
{P_0(X_i\notin E_t)}
\\=
\frac{1/m}{r_t/m}
=
\frac1{r_t}.
\end{align*}
Since $Y_t=1$ exactly when $X_i=j$, we obtain $P_0(Y_t=1\mid\mathcal F_{t-1}) = \frac1{r_t}$. This proves the first point of the lemma.

Now fix $h \in [m]$. There are three cases.
\begin{enumerate}
    \item First, suppose that $h\in E_t$. In this case, for any $\ell \not \in E_t$,
\begin{align*}
P_h(X_i=\ell\mid X_i\notin E_t)
=
\frac{P_h(X_i=\ell \text{ and } X_i \not \in E_t)}
{P_h(X_i\notin E_t)}
\\=
\frac{1/(m+\alpha)}{r_t/(m+\alpha)}
=
\frac1{r_t}.
\end{align*}
Consequently, $P_h(Y_t=1\mid\mathcal F_{t-1}) = \frac1{r_t}$ for $h\in E_t$. This proves the second point of the lemma.

\item Second, suppose that $h=j$ (so $h \not \in E_t$).
\begin{align*}
P_h(X_i=h\mid X_i\notin E_t)
=
\frac{P_h(X_i=h \text{ and } X_i \not \in E_t)}
{P_h(X_i\notin E_t)}
\\=
\frac{(1+\alpha)/(m+\alpha)}{((r_t-1)\cdot 1+(1+\alpha))/(m+\alpha)}
=
\frac{1+\alpha}{r_t+\alpha}.
\end{align*}

\item Finally, suppose that $h\notin E_t\cup\{j\}$.
\begin{align*}
P_h(X_i=j\mid X_i\notin E_t)
=
\frac{P_h(X_i=j \text{ and } X_i \not \in E_t)}
{P_h(X_i\notin E_t)}
\\=\frac{1/(m+\alpha)}
{(r_t+\alpha)/(m+\alpha)}
=
\frac1{r_t+\alpha}.
\end{align*}
\end{enumerate}
\end{proof}

\begin{proof}{Proof of Lemma~\ref{lem:sum_h_bound}} We now sum $D_{\mathrm{KL}}\left(P_0^{\mathsf T}\middle\|P_h^{\mathsf T}\right)$ over all possible  $h \in [m]$. The $k_t$ candidates in $E_t$ contribute zero by the first and second point of the above lemma. Among the $r_t$ remaining candidates, there is one value of $h$ namely  $h=j$, which contributes $\operatorname{kl}\left(
\frac1{r_t},
\frac{1+\alpha}{r_t+\alpha}
\right)$ , and there are $r_t-1$ values of  $h\notin E_t\cup\{j\}$, each of which contributes $\operatorname{kl}\left(
\frac1{r_t},
\frac1{r_t+\alpha}
\right)$. Therefore,
\begin{align*}
\sum_{h=1}^m
\operatorname{kl}\left(
P_0(Y_t=1\mid\mathcal F_{t-1}),
P_h(Y_t=1\mid\mathcal F_{t-1})
\right) \\=
(r_t-1)
\operatorname{kl}\left(
\frac1{r_t},
\frac1{r_t+\alpha}
\right)
+
\operatorname{kl}\left(
\frac1{r_t},
\frac{1+\alpha}{r_t+\alpha}
\right).
\end{align*}

 We will first show $\operatorname{kl}\left(\frac1{r_t},\frac1{r_t+\alpha}\right) \le \frac{\alpha^2} {r_t^2(r_t+\alpha-1)}$. We will use the  inequality $\operatorname{kl}(p,q) \le \frac{(p-q)^2}{q(1-q)}$. 
 Set 
 $p=\frac1{r_t}, q=\frac1{r_t+\alpha}$. Then $p-q = \frac1{r_t}-\frac1{r_t+\alpha} = \frac{\alpha}{r_t(r_t+\alpha)}$
and
$q(1-q) = \frac1{r_t+\alpha} \left(1-\frac1{r_t+\alpha}\right) = \frac{r_t+\alpha-1}{(r_t+\alpha)^2}$.
Substituting these expressions gives $\operatorname{kl}\left(\frac1{r_t},\frac1{r_t+\alpha}\right) \le \frac{\alpha^2} {r_t^2(r_t+\alpha-1)}$ and hence 
$(r_t-1) \operatorname{kl}\left(\frac1{r_t},\frac1{r_t+\alpha}\right)\le\frac{\alpha^2(r_t-1)}{r_t^2(r_t+\alpha-1)}$.

Now we will show that $\operatorname{kl}\left(\frac1{r_t},\frac{1+\alpha}{r_t+\alpha}\right) \le \frac{\alpha^2(r_t-1)}
{r_t^2(1+\alpha)}$. Set $ p=\frac1{r_t},q=\frac{1+\alpha}{r_t+\alpha}$.
We have $q-p = \frac{1+\alpha}{r_t+\alpha} - \frac1{r_t} = \frac{r_t(1+\alpha)-(r_t+\alpha)}{r_t(r_t+\alpha)}=\frac{\alpha(r_t-1)}{r_t(r_t+\alpha)}$.
Moreover, $1-q =1-\frac{1+\alpha}{r_t+\alpha}=\frac{r_t-1}{r_t+\alpha}$,
and therefore $q(1-q)=\frac{(1+\alpha)(r_t-1)}{(r_t+\alpha)^2}$.
Thus we obtain $\operatorname{kl}\left(\frac1{r_t},\frac{1+\alpha}{r_t+\alpha}\right) \le \frac{\alpha^2(r_t-1)}
{r_t^2(1+\alpha)}$.

Wlog we have $r_t \ge 2$. For $r_t\ge2$ we have
\begin{align*}
(r_t-1) \operatorname{kl}\left(\frac1{r_t},\frac1{r_t+\alpha}\right)+\operatorname{kl}\left(\frac1{r_t},\frac{1+\alpha}{r_t+\alpha}\right)\\ \le
\frac{\alpha^2(r_t-1)}{r_t^2}\left(\frac1{r_t+\alpha-1}+\frac1{1+\alpha}\right)\\
\\ \le
\frac{\alpha^2(r_t-1)}{r_t^2}\left(\frac1{r_t-1}+1\right)=\frac{\alpha^2}{r_t}.
\end{align*}

Thus we obtain
\begin{align*}
&\sum_{h=1}^m D_{\mathrm{KL}}\left(P_0^{\mathsf T}\middle\|P_h^{\mathsf T}\right)=\\ &\mathbb E_0\left[\sum_{t=1}^{Q}\sum_{h=1}^m\operatorname{kl}\left(
P_0(Y_t=1\mid\mathcal F_{t-1}),P_h(Y_t=1\mid\mathcal F_{t-1})\right)
\right]\le \\&
\alpha^2\mathbb E_0\left[\sum_{t=1}^{Q}\frac1{m-k_t}\right].
\end{align*}

We now bound the final expectation in a simple way. For every voter  $i \in \mcV$, let $Q_i$ be the number of distinct queries made in that row. The successive queries in that row have $k_t=0,1,\ldots,Q_i-1$. Therefore, for every transcript,
\begin{align*}
\sum_{t:\,i_t=i}\frac1{m-k_t}
=
\sum_{\ell=1}^{Q_i}
\frac1{m-\ell+1} \le \frac{Q_i}{m}
\sum_{r=1}^m\frac1r
=
\frac{H_m}{m}Q_i,
\end{align*}
where the inequality in above follows from the fact that the sequence $ \frac1m,\frac1{m-1},\ldots,1 $
is nondecreasing and hence the average of its first $Q_i$ terms is at most the average of all $m$ terms. 
Summing  over all $i \in \mcV$ gives
\[
\sum_{t=1}^{Q}\frac1{m-k_t}
\le
\frac{H_m}{m}\sum_{i=1}^nQ_i
=
\frac{H_m}{m}Q
\le
\frac{H_m}{m}q.
\]
Therefore, we have now
\[
\sum_{h=1}^m
D_{\mathrm{KL}}\left(
P_0^{\mathsf T}\middle\|P_h^{\mathsf T}
\right)
\le
\frac{\alpha^2H_m}{m}q.
\]
\end{proof}


\distortionbestarm*

\begin{proof}
Set $\eta=\dfrac{c-1}{3c-2}\in(0,1)$, and for $j \in \mcC$ define the social welfare $N_j := \SW(j)= \sum_i\ind{X_i=j}$. Now for $h \in [m]$, define the good event 
\[
G_h=\Big\{N_h \ge (1-\eta)\tfrac{n(1+\alpha)}{m+\alpha}\ \text{ and }\
N_j \le (1+\eta)\tfrac{n}{m+\alpha}  \forall j\neq h\Big\} .
\]
Note that $(1-\eta)(1+\alpha)/(1+\eta) = 2c-1$. Then on $G_h$, the ratio $\SW(h)/\SW(j) \ge 2c-1$. We first show that $\Pr_{P_h}(G_h)\ge \tfrac{19}{20}$.

For this, under $P_h$, $N_h\sim\Bin\!\big(n,\tfrac{1+\alpha}{m+\alpha}\big)$ and, for $j\ne h$,
$N_j\sim\Bin\!\big(n,\tfrac{1}{m+\alpha}\big)$, with means $\mu_h,\mu_j\ge \tfrac{n}{2m}$. Then the 
multiplicative Chernoff bound gives

\begin{eqnarray*}
\Pr[N_h<(1-\eta)\mu_h]\le e^{-\eta^2\mu_h/2}  \le  e^{-\eta^2 n/(6m)}, \, \text{and} \\
\Pr[N_j>(1+\eta)\mu_j]\le e^{-\eta^2\mu_j/3} \le  e^{-\eta^2 n/(6m)} \, .
\end{eqnarray*}

A union bound over the $m$ tail events yields
$\Pr(G_h^c)\le m\exp(-\eta^2 n/(6m))$, and for $n\ge 6m\ln(20m)/\eta^2$, this is at most $1/20$.

Now fix $h \in [m]$, and let $V\in G_h$ be a realized profile for the voters. Define
\[
p_V:=\Pr_{\mathrm{alg}}[\jhat=h\mid V]
\]
be the probability that the algorithm returns $h$. 

On $V\in G_h$ every $j\ne h$ satisfies $\SW(j)\le \SW(h)/(2c-1)$, so the algorithm's expected welfare must satisfy 
\[
\E[\SW(\jhat)\mid V] \le p_V\,\SW(h)+(1-p_V)\frac{\SW(h)}{2c-1}.
\]
Since the distortion is at most $c$, $\E[\SW(\jhat)\mid V]\ge \SW(h)/c$ for this
profile. Dividing by $\SW(h)$ and rearranging,
\[
p_V+\frac{1-p_V}{2c-1} \ge \frac{1}{c} \, ,
\]
or $p_V \ge 1/(2c)$. Since $G_h$ occurs with probability at least $19/20$, we get that  $P_h(\jhat=h) \ge 19/(40c)$.
\end{proof}

\distortionaverageargument*

\begin{proof}
Because $\sum_{h=1}^m P_0(\jhat=h)\le 1$, at most $m/2$ indices can have
$P_0(\jhat=h)>2/m$, and hence the set $\mathcal H=\{h:\,P_0(\jhat=h)\le 2/m\}$ has size 
$|\mathcal H|\ge m/2$. Fix $h\in\mathcal H$. By the lemma assumption, and the choice of $\mathcal H$,
\[
P_h(\mathbf{1}_{\jhat = h})-P_0(\mathbf{1}_{\jhat=h}) \ge s-\tfrac{2}{m} \ge \tfrac{s}{2}
\]
where the inequality follows since $m\ge 4/s$.

Now consider the map $\mathsf T \mapsto \mathbf{1}_{\jhat=h}$, which outputs 1 if on transcript $\mathsf T$, the mechanism returns $\jhat=h$, and $0$ otherwise. This map is deterministic, since given $\mathsf T$ (which includes the random seed), the mechanism is deterministic. Then by the data processing inequality,
\[
\KL{\PT{0}}{\PT{h}} \ge \KL{\Ber\!\big(P_0(\mathbf{1}_{\jhat=h})\big)}{\Ber\!\big(P_h(\mathbf{1}_{\jhat=h})\big)}
\]
We then use Pinsker's inequality, $\KL{P}{Q}\ge 2\,d_{\mathrm{TV}}(P,Q)^2$, together with the fact that for two Bernoulli distributions, the total variation distance is equal to the gap of their means, getting
\[
\KL{\PT{0}}{\PT{h}} \ge  2\big(P_h(\mathbf{1}_{\jhat=h})-P_0(\mathbf{1}_{\jhat=h})\big)^2 \ge \frac{s^2}{2}.
\]
 Summing over the $\ge m/2$ indices in $\mathcal H$,
\begin{eqnarray*}
\sum_{h=1}^m \KL{\PT{0}}{\PT{h}} & \ge ~ \sum_{h\in\mathcal H}\KL{\PT{0}}{\PT{h}} \\
 & \ge \displaystyle \frac{m}{2}\cdot\frac{s^2}{2} = \frac{m s^2}{4}. \qedhere
\end{eqnarray*}
\end{proof}

\section{Proof of Theorem~\ref{thm:lb-oblivious}}

\rankawaretheorem*

\begin{proof}
Fix any constant $\alpha>1$ and let $d=\ceil{5\alpha}$.
Let $m\ge 4d^2$ and $n\ge m$. Suppose, for the sake of contradiction, that there exists a rank-aware mechanism with distortion at most $\alpha$ that makes at most $q\le m^2/(2d^4)$ cardinal queries in the worst case. Let $s:=\ceil{nd/m}$.



We now construct a family of instances $I_1$, $\ldots$, $I_d$ which will show our contradiction. Fix pairwise disjoint sets of candidates $S_1, \ldots, S_d \subseteq [m]$ with
$|S_t| = d$, and distinguish one candidate $C_t \in S_t$ for each $t \in [d]$. We partition $ds$ voters into $d$ blocks
$B_1,\ldots,B_d$ of size $s$ each. Since $n\ge m$, we have $nd/m\le s=\ceil{nd/m}\le 2nd/m$. Since $m\ge 4d^2$, we have $ds\le 2nd^2/m\le n/2$. The remaining $r:=n-ds$ voters are called \emph{residual voters}. We define a fixed ordinal ranking for the voters, identical across the instances $I_1$, $\ldots$, $I_d$.


\paragraph*{Ordinal profile.} For $t \in [d]$, every voter in block $B_t$ ranks the representative candidate $C_t$ first, followed by  the candidates of $S_t\setminus\{C_t\}$ in an arbitrary but fixed order, and then the remaining
candidates in a fixed order. All residual voters use a fixed arbitrary ranking.

\paragraph*{Cardinal utilities.} For an instance $I_t$, $t \in [d]$, we define the utilities in the following way.
\begin{itemize}
\item Every voter $i \in B_t$ has utility $1$ for candidate $C_t$ and $0$ for every other candidate.
  \item Every voter $i \in B_{t'}$ for $t' \ne t$ has utility $1/d$ on each candidate in $S_{t'}$, and $0$ for all other candidates.
  \item Every residual voter has utility $1/m$ for every candidate.
\end{itemize}
It can be checked that each voter has unit-sum utility which is consistent with the ordinal ranking. 
 
\paragraph*{Welfare gap.}
Residual voters contribute exactly $r/m = (n - ds)/m$ to every candidate.
Since $S_1, \ldots, S_d$ are pairwise disjoint, in
instance $I_t$ the block $B_{t'}$ for $t' \ne t$ contributes only to
candidates in $S_{t'}$, and the block $B_t$ contributes only to $C_t$.
Hence, for instance $I_t$,
\[
   \sw(C_t) = s + \frac{r}{m},
  \qquad
   \sw(c) = \frac{s}{d} + \frac{r}{m}
    \text{ for } c \in S_{t'},\ t' \ne t,
\]
\[
   \sw(c) \le \frac{r}{m}   \text{ otherwise} \, .
\]

Therefore, for the instance $I_t$,
$ \sw^{*} =  \sw(C_t) = s + r/m$ and every candidate $c \ne C_t$
satisfies $ \sw(c) \le \tfrac{s}{d} + \tfrac{r}{m}$.
 
\paragraph*{Randomizing over instances.}
Choose an instance $I_t$  where $t \sim \mathrm{Unif}[d]$.

Let $((i_1,j_1), (i_2,j_2), \ldots, (i_Q,j_Q))$ denote
the sequence of oblivious cardinal queries made by the
mechanism, where $Q \le q$ for every realization of its
internal randomness. Define the event
\[
  \mathcal{E}  =  \left\{ \exists \, \ell \in [Q], t' \in [d] \, : i_\ell \in B_{t'} \text{ and } j_\ell \in S_{t'} \right\} \, . 
\]

Thus the event $\mathcal{E}$ occurs when the mechanism queries a non-residual voter $i \in B_{t'}$ for a candidate $j \in S_{t'}$. There are $ds$ non-residual voters, each of whom has
$d$ candidates associated with their block.
Since each query samples a voter-candidate pair uniformly
at random, by the union bound, we have

\begin{equation}\label{eq:badprob}
   \Pr\big[\mathcal{E}\big]  \le  \frac{d^2sq}{mn} \le \frac{2d^3q}{m^2}
    \le \frac{1}{d} \, .
\end{equation}
where the second inequality follows from
$s\le 2nd/m$ and the last inequality follows from
$m^2/q(m)\ge 2d^4$. The key observation is that under event $\mathcal{E}^c$, the transcript carries no information that allows it to distinguish between the instances. Therefore, under event $\mathcal{E}^c$, the probability that the mechanism returns $C_t$ is at most $1/d$. Therefore with \eqref{eq:badprob} we can say,
\[
   \Pr\big[\hat{\jmath} = C_t\big]
   \le 
   \Pr\big[\hat{\jmath} = C_t \,\big|\, \mathcal{E}^c\big] +  \Pr\big[\mathcal{E}\big]
   \le 
  \frac{1}{d} + \frac{1}{d} \, .
\]

Averaging over all instances:
\[
\frac{1}{d}\sum_{t=1}^{d}  \Pr_{I_t}[\hat{\jmath} = C_t]\le \frac{2}{d} \, .
\]
Therefore, there exists $j^{\dagger}$ that satisfies
$p := \Pr_{I_{j^{\dagger}}}[\hat{\jmath} = C_{j^{\dagger\displaystyle }}]
 \le \frac{2}{d} $. Now, consider the instance $I_{t^\dagger}$.
By the welfare gap established above, we have
\begin{align*}
    \E[\sw(\hat{\jmath})]
    &\le p\left(s+\frac{r}{m}\right)
    +(1-p)\left(\frac{s}{d}+\frac{r}{m}\right)\\
    &\le p\left(s+\frac{r}{m}\right)
    +\frac{s}{d}+\frac{r}{m}.
\end{align*}
Dividing both sides by $\sw^*=s+r/m$, we obtain
\begin{align*}
    \frac{\E[\sw(\hat{\jmath})]}{\sw^*}
    &\le p+\frac{s/d+r/m}{s+r/m}\\
    &\le p+\frac{1}{d}+\frac{r}{ms}\\
    &\le \frac{2}{d}+\frac{1}{d}+\frac{n}{ms}\\
    &\le \frac{2}{d}+\frac{1}{d}+\frac{1}{d}\\
    &=\frac{4}{d},
\end{align*}
where the last inequality follows from $s\ge nd/m$. Hence the expected distortion of the mechanism on instance  $I_{j^{\dagger}}$ is at least $d/4 > \alpha$ since we take $d = \ceil{5 \alpha}$. This completes the proof.

\end{proof}

\section{Proof of Theorem~\ref{thm:ordinal-alpha-lower}}

\ordinalalphalower*

\begin{proof}
Let $K=\lfloor m/(8\alpha)\rfloor$ and $b=\lfloor n/K\rfloor$. Partition any $Kb$ voters into $K$ blocks $B_1,\ldots,B_K$, each containing $b$ voters.

For every voter in block $B_j$, fix an ordinal ranking in which candidate $j$ is ranked first, followed by the remaining candidates in an arbitrary fixed order. For every $h\in[K]$, define a unit-sum valuation profile $V^{(h)}$ as follows.  Every voter in the special block $B_h$ assigns utility $1$ to candidate $h$ and utility $0$ to every other candidate, which is consistent with the ordinal ranking. All remaining voters assign utility $1/m$ to every candidate.

For any $h \in [K]$, under profile $V^{(h)}$, candidate $h$ has welfare
$ \sw(h)=b+\frac{n-b}{m},$ whereas every candidate $j\ne h$ has welfare $\sw(j)=\frac{n-b}{m}$. Therefore, the welfare ratio:
\[
D:=\frac{\sw(h)}{\sw(j)}=1+\frac{bm}{n-b}\ge1+\frac{m}{2K}\ge1+4\alpha\ge4\alpha
\]
where the first and second inequalities are true because $b\ge n/(2K)$ and $K\le m/8$ respectively. Now, fix any algorithm making $q$ queries. We claim the following.
\begin{clm}\label{clm:1}
    There exists some $h\in[K]$ such that,
    on profile $V^{(h)}$, the probability $p_h$ that the algorithm outputs $h$ satisfies, $p_h\le\frac{q+1}{K}$.
\end{clm}

Using the claim, we first show this proves the theorem. On profile $V^{(h)}$, every candidate $j$ other than $h$ has welfare $\sw(j) = \frac{n-b}{m}$. Therefore, the expected welfare of the algorithm is $p_h\cdot\sw(h)+(1-p_h)\cdot\sw(j) =\sw(j)\bigl(1+p_h(D-1)\bigr).$ For the distortion to be at most $\alpha$, it is necessary that $\frac{D}{1+p_h(D-1)}\le\alpha.$
Rearranging gives,
\[
p_h\ge\frac{D-\alpha}{\alpha(D-1)}\ge \frac{3}{4\alpha}
\]
where the inequality is true because $D\ge 4\alpha$. Using Claim \ref{clm:1}, we obtain $\frac{q+1}{K}\ge\frac{3}{4\alpha}.$ Since $K\ge m/(16\alpha)$ and $m/\alpha^2\ge64$, this implies $q=\Omega(m/\alpha^2)$.
\end{proof}

\begin{proof}[Proof of Claim \ref{clm:1}]
    A query to any voter in a non-special block returns $1/m$, irrespective of the queried candidate. On the other hand, a query to any voter in the special block returns either zero or one, and hence immediately reveals that the queried block is special. Thus, one query  determines whether that block  is special. If the hidden index $H$ is chosen uniformly from $[K]$ and the algorithm is run on $V^{(h)}$, the probability that any query is in a special block is at most $q/K$. Thus, the probability that the output candidate is $H$ is at most $\frac{q}{K} \cdot 1 + (1-q/K) \cdot \frac{1}{(K-q)} \le \frac{q+1}{K}$. This also implies there exists an $h \in [K]$ such that  on profile $V^{(h)}$, the probability $p_h$ that the algorithm outputs candidate $h$ satisfies $p_h\le\frac{q+1}{K}$.
\end{proof}

\section{Proof of Theorem~\ref{thm:ordinal-epsilon-lower}}

For the theorem, it only remains to prove Claim~\ref{claim:bcireduction}.

\bcireduction*

\begin{proof}
Fix $h\in[m]$, and let $\mathcal P_h$ denote the distribution of the valuation profile when $C_h$ is the biased coin. Write $n=mb+r$, where $b=\lfloor n/m\rfloor$ and $0\le r<m$. For every $j\in[m]$, let
\begin{equation*}
  S_j=\sum_{s=1}^b \mathbf{1}\{Z_{j,s}=H\}
\end{equation*}
be the number of heads in block $B_j$.

Among the $mb$ voters in the blocks, exactly $mb-\sum_{\ell=1}^m S_\ell$ are associated with a tail and assign
utility $1/m$ to every candidate. The $r$ voters outside the blocks also assign utility $1/m$ to every candidate. Thus the common welfare contribution from these voters is
\begin{equation*}
  C_V=\frac{mb-\sum_{\ell=1}^m S_\ell+r}{m}
     =\frac{n-\sum_{\ell=1}^m S_\ell}{m}.
\end{equation*}
Each head in $B_j$ contributes one additional unit of welfare to candidate $j$, so $\operatorname{SW}(j)=C_V+S_j$ for every $j\in[m]$.

Define the event
\begin{equation*}
  \mathcal G_h=
  \left\{
    S_h\ge b\left(\frac12+\frac{3\gamma}{4}\right)
    \quad\text{and}\quad
    S_j\le b\left(\frac12+\frac{\gamma}{4}\right)
    \text{ for every }j\ne h
  \right\}.
\end{equation*}
Under $\mathcal P_h$, we have $S_h\sim\operatorname{Bin}(b,1/2+\gamma)$ and $S_j\sim\operatorname{Bin}(b,1/2)$ for every $j\ne h$. Each threshold in the definition of $\mathcal G_h$ is at distance $b\gamma/4$ from the corresponding mean. By Hoeffding's inequality and a union bound over the $m$ candidates,
\begin{equation*}
  \Pr_{\mathcal P_h}(\mathcal G_h^c)
  \le m\exp\left(-\frac{b\gamma^2}{8}\right).
\end{equation*}
Since $n\ge C m\log(m)/\epsilon^2$ and
$b=\lfloor n/m\rfloor\ge n/(2m)$ for $n\ge m$, substituting
$\gamma=16\epsilon$ gives
\begin{equation*}
  \frac{b\gamma^2}{8}\ge 16C\log m.
\end{equation*}
Consequently, for a sufficiently large universal constant $C$,
$\Pr_{\mathcal P_h}(\mathcal G_h^c)\le m^{1-16C}\le 1/20$.

It remains to verify the welfare gap on $\mathcal G_h$. Fix $j\ne h$. By the definition of $\mathcal G_h$,
\begin{equation*}
  S_h-S_j\ge \frac{b\gamma}{2}.
\end{equation*}
Moreover, $S_j\le b(1/2+\gamma/4)<b$ since $\gamma<1/2$.
As $S_j$ is an integer, this gives $S_j\le b-1$. In particular,
at least one voter in $B_j$ is associated with a tail, so $C_V>0$. Also, $C_V\le n/m=b+r/m<b+1$. Combining these bounds gives $0<C_V+S_j<2b$. Therefore,
\begin{equation*}
  \frac{\operatorname{SW}(h)}{\operatorname{SW}(j)}
  =1+\frac{S_h-S_j}{C_V+S_j}
  >1+\frac{b\gamma/2}{2b}
  =1+\frac{\gamma}{4}
  =1+4\epsilon.
\end{equation*}
This holds simultaneously for every $j\ne h$ on $\mathcal G_h$,
which has probability at least $19/20$.
\end{proof}

\end{document}